\documentclass[12pt,a4paper,english]{article}
\usepackage{mathptmx,courier,helvet,float,textcomp,setspace,geometry,array,cite,babel}
\usepackage{graphics,fancybox,fancyhdr,wrapfig,soul}
\usepackage[T1]{fontenc}
\usepackage[utf8]{inputenc}
\usepackage[final]{pdfpages}
\usepackage{fix-cm,amsmath}
\usepackage{textcomp}
\usepackage{wasysym}
\usepackage{fontawesome5}
\usepackage{hyperref}
\makeatletter

\newcommand{\address}[1]{\vspace{-2.8em}\begin{center} #1 \end{center}\begin{large}\end{large}}
\begin{document}

\pagestyle{plain}
\pagenumbering{arabic}

\title{\textbf{\large Flexible PVDF--BaSn$_{0.05}$Ti$_{0.95}$O$_{3}$ composites for integrated energy Storage, harvesting, and sensing}}

\author{\small{Subhasis Sarangi\textsuperscript{1}, Saurabh Kumar Mishra\textsuperscript{1}, Archana Hota\textsuperscript{2}, Amritendu Roy\textsuperscript{2} and P. M. Sarun\textsuperscript{1}\thanks{Corresponding Author
(E--mail:sarun@iitism.ac.in, Tel: +91--326--2235887, Fax: +91--326--2296563.)
} }} 
\date{\small \today}
\maketitle
\address{\small \textsuperscript{1}Functional Ceramics Laboratory, Department of Physics, \\Indian Institute of Technology (Indian School of Mines), Dhanbad -- 826004, Jharkhand, INDIA.
\newline
\textsuperscript{2}School of Minerals, Metallurgical and Materials Engineering, Indian Institute of Technology Bhubaneswar, Jatni, Khurda-752050, Orissa, INDIA}

\doublespacing

\begin{abstract}

In this work, flexible PVDF--BaSn$_{0.05}$Ti$_{0.95}$O$_{3}$ (PVDF--BST) composites were prepared by the solution casting method. The phase purity of BST and the development of composite films containing both PVDF and BST phases are confirmed by XRD analysis. The lattice vibrations of the filler BST are confirmed by Raman spectroscopy. FESEM analysis shows well--defined grains at higher filler loadings. FTIR analysis reveals a systematic enhancement of the electroactive {$\beta$}--phase from {\textasciitilde} 75 \% to {\textasciitilde} 90 \% with the incorporation of BST filler. Dielectric analysis confirms an increase in dielectric constant with controlled dielectric loss, while electrical analysis provides insight into charge transport and relaxation mechanisms. The d$_{33}$--coefficient increases from {\textasciitilde} 3 pC/N to {\textasciitilde} 13 pC/N with increasing BST, indicating a stronger electromechanical coupling of PVDF--25 wt\% BST. PE--loop reveals a higher remnant polarization and energy storage (W$_{store}$) property of 0.0351 $\mu$C/cm$^{2}$ and 12.754 mJ/cm$^{3}$ for PVDF--25 wt\% BST, respectively. Under load--dependent conditions, PVDF--25 wt\% BST composites produce an output voltage of 28.18 {\textpm} 1.47 V and current of 0.406 {\textpm} 0.034 $\mu$A at an ideal resistance of 10 k$\Omega$, resulting in a maximum power output of 11.44 {\textpm} 1.13 $\mu$W. Furthermore, finger--tapping generates an open--circuit voltage of {\textasciitilde} 1.5 V. Energy storage, energy harvesting, and finger--tapping--based biomechanical energy harvesting demonstrate the integrated multifunctionality.

\end{abstract}

\newpage

\section{Introduction}
The rapid development of wearable technology, the Internet of Things (IoT), and portable electronics increases the need for long--lasting, self--sufficient power sources that require fewer battery replacements. Batteries are bulky, have short lifetimes, and raise environmental concerns during disposal. Therefore, people are exploring different energy--harvesting technologies to get mechanical energy from the environment \cite{sanislav2021energy,ghazanfarian2021piezoelectric}. Piezoelectric energy harvesting (PEH) is one of the most promising techniques for converting mechanical energy into electrical energy, due to its efficient energy conversion, simple design, and ability to operate effectively under low--frequency mechanical sources such as human motion, vibrations, and sound \cite{ghazanfarian2021piezoelectric,liang2021review}.

Among various piezoelectric materials, Poly (vinylidene fluoride) (PVDF) and its copolymers are attracting considerable interest due to their low weight, superior mechanical flexibility, chemical stability, and ease of large--area manufacturing \cite{mohammadpourfazeli2023future,ahbab2025comprehensive}. PVDF crystallizes into five polymorphic phases: $\alpha$, $\beta$, $\gamma$, $\delta$, and $\varepsilon$, with phases $\alpha$, $\beta$, and $\gamma$ being commercially available. In particular, the electroactive $\beta$--phase of PVDF exhibits strong piezoelectric behavior, making it highly suitable for dielectric, ferroelectric, and piezoelectric applications, as well as flexible and wearable devices \cite{parangusan2024development,tu2020precipitation,kumar2018enhancement}. However, the low piezoelectric coefficients and dielectric permittivity of the pristine PVDF limit its output capability in practical nanogenerator applications. To address these limitations, high--dielectric and piezoelectric ceramic fillers are actively investigated as an effective technique to enhance interfacial charge accumulation, polarization, and electromechanical coupling in the PVDF matrix \cite{zhang2016enhanced}.

Among different ceramic filler barium titanate (BaTiO$_{3}$) (BT)--based ceramics are widely explored as lead--free piezoelectric materials due to their high dielectric constant, outstanding piezoelectric characteristics, and environmental friendliness. Incorporating BT ceramics into PVDF enhances dielectric permittivity, polarization, and local electric fields at the interfaces compared to pure PVDF, thereby promoting $\beta$--phase nucleation and improving piezoelectric performance \cite{veved2022review}. Furthermore, interfacial polarization and effective stress transfer from the flexible polymer matrix to the rigid ceramic fillers improve electromechanical coupling \cite{bouhamed2024comprehensive}. Despite numerous studies on PVDF--BaTiO$_{3}$--based composites, systematic research into the energy harvesting performance of PVDF incorporated with Sn--modified BaTiO$_{3}$ ceramics has yet to be performed. PVDF--BST composites are expected to exhibit enhanced piezoelectric energy--harvesting performance due to improved interfacial polarization and electroactive phase formation as a tiny elemental substitution of Sn (i.e. 5\%) (BaSn$_{0.05}$Ti$_{0.95}$O$_{3}$) (BST) modifies the lattice characteristics, resulting in increased dielectric and ferroelectric properties with lower dielectric loss \cite{kumari2021effect}[*]. Specifically, the effect of BST filler concentration in the PVDF matrix on output voltage, current, and power has been comprehensively unexplored.

This work investigates the piezoelectric energy--harvesting performance and energy storage capability of flexible PVDF--BST composite films with varying BST concentrations (0 wt\%, 5 wt\%, 10 wt\%, 15 wt\%, 20 wt\%, and 25 wt\%) at RT. The synthesis, structural, dielectric, ferroelectric, and piezoelectric properties of PVDF--BST composite films were thoroughly studied. The piezoelectric output properties were systematically examined without additional electrical poling. The energy storage measurements were derived from the P--E hysteresis loop, and the effects of ceramic filler incorporation on energy harvesting properties were also assessed.

\section{Experimental details}

BaCO$_{3}$, TiO$_{2}$, and SnO$_{2}$ (\textit{Alpha Aesar} with 99.99 \% purity) were used as initial ingredients in appropriate stoichiometric ratios to synthesize the BaSn$_{0.05}$Ti$_{0.95}$O$_{3}$ (BST) ceramics via the conventional solid--state reaction. The initial ingredients were thoroughly mixed using an agate mortar and pestle, first under dry conditions for 30 minutes, followed by mixing in an acetone medium for 4 hours to ensure uniform dispersion. The mixed powder was calcined at 950 {\textcelsius} for 4 hours. The calcined powder was again mixed thoroughly, first under dry conditions for 30 minutes and then in an acetone medium for 4 hours to ensure uniformity. The uniformly mixed powder was dried at 200 {\textcelsius} for 2 hours. 5 wt\% of polyvinyl alcohol (PVA) was used as a binder to prepare green pellets with a thickness of approximately 1.7 mm and a diameter of approximately 12 mm. These green pellets were sintered for 4 hours at 1300 {\textcelsius} in a high--temperature muffle furnace. The pellets were ground once more to synthesize the required BST powder. The overall synthesis procedure to get the BST powder is summarized below in Figure~\ref{Figure:SSR}.

The PVDF--BST composite was prepared by the solvent casting method. PVDF (\textit{Alfa Aesar}) was added to N, N--dimethylformamide (DMF) (\textit{Alfa Aesar}) and continuously stirred for 2 hours to ensure complete dissolution of the polymer, resulting in a clear and homogeneous solution. The solution was mixed with BST powder in different weight percentages (0 wt\%, 5 wt\%, 10 wt\%, 15 wt\%, 20 wt\%, and 25 wt\%) and continuously stirred until the ceramic particles were properly dispersed. The solutions were poured into a petri dish and placed in a hot--air oven at 130 {\textcelsius} for 6 hours to ensure complete evaporation of the solvent. The composite film was obtained for further analysis and fabrication of a flexible piezoelectric energy harvesting (PEH) device. A schematic illustration of the preparation of the PVDF--BST composite and the fabrication of the PEH device is shown in Figure~\ref{Figure:SC}.

X--ray diffraction (XRD) with CuK$_{\alpha1}$ radiation (\textit{Rigaku, SmartLab Studio II}) was used to analyze the structure of the synthesized BST over a 2${\theta}$ range of 20{\textdegree} to 80{\textdegree} and for PVDF--BST composites over a 2${\theta}$ range of 10{\textdegree} to 80{\textdegree} at room temperature (RT). \textit{X\textquoteright pert Highscore Plus} was used to analyze the obtained XRD patterns of the BST powder. The Rietveld refinement of experimental data was employed to analyze the structural parameters of BST powder using the \textit{FullProf Suite}. Raman spectroscopy measurements were performed with a \textit{Horiba LabRAM HR--UV--Open} system at RT. A Field Emission Scanning Electron Microscope (FESEM) (\textit{Carl Zeiss Supra 55}) was used to analyze the surface morphology. \textit{ImageJ}, a free, Java--based image analysis tool, was used to estimate grain size. FTIR analysis was performed on an \textit{Invenio S, Bruker Optik}.

The prepared polymer composite film was first bonded to an aluminium (\textit{Al}) tape, which served as the bottom electrode for the PEH device. After carefully positioning the composite films on the bottom \textit{Al} electrode, a second \textit{Al} tape was attached as the top electrode, thereby preventing direct contact between them. Two copper wires were attached to the top and bottom electrodes to form the PEH and enable the electrical measurements of the composites. The effective area of the PEH was approximately $1 \times 1$ cm$^{2}$. Finally, the PEH device was enclosed with insulating tape to isolate it and prevent short--circuiting of the electrical connections.

Dielectric, impedance, conductivity, and modulus data were measured at RT over the frequency range of 100 Hz to 1 MHz using an LCR Hitester (\textit{HIOKI--3532}) with a virtual interface designed in LabVIEW and connected with a personal computer (PC). A standard polarization- electric field (P--E) loop ferroelectric test system (\textit{Marine, 20 PE 1 KHz 0.1N}) was used to measure the ferroelectric behavior of all the composites. The d$_{33}$ coefficient was measured using a d$_{33}$ piezometer (\textit{Marine, D33PZ01}) at a fixed frequency of 110 Hz, while the output voltage and current were recorded using a high--resistance electrometer (\textit{Keithley, 6517B}).

\section{Results and discussion}

Figure~\ref{Figure:XRD} (a) shows the Rietveld refinement patterns of the XRD data for BaSn$_{0.05}$Ti$_{0.95}$O$_{3}$ ceramic sintered at 1300 {\textcelsius} for 4 h, recorded in the 2$\theta$ range of 20{\textdegree} to 80{\textdegree}. Every diffraction peak is intense and sharp, indicating good crystallinity of the sample. No secondary phase is present in the XRD pattern. The absence of any secondary phases and the phase purity of the synthesized BST ceramics are confirmed by the good agreement of all observed reflections with the standard ICDD PDF card No. 00--005--0626. The \textit{P4mm} space group was used for Rietveld refinement, and the refined pattern shows a good agreement between the calculated and observed patterns, confirming a reliable fit with $\chi^2$ = 4.79. The obtained lattice parameters are a = b = 4.0056 {\AA} and c = 4.0170 {\AA} (a = b {\textless} c) from the Rietveld refinement of the XRD data.  This clearly confirms the tetragonal phase of the BST ceramics.

Figure~\ref{Figure:XRD} (b) shows the XRD pattern of PVDF--BST composites (0 wt\%, 5 wt\%, 10 wt\%, 15 wt\%, 20 wt\%, and 25 wt\%) at RT. The diffraction peaks in the XRD pattern of PVDF--BST (0 wt\%) (i.e. PVDF) are located at 2$\theta$ = 18.70{\textdegree}, 20.16{\textdegree}, 26.30{\textdegree}, 36.58{\textdegree}, 39.26{\textdegree}, and 42.30{\textdegree}.  The peaks observed at 2$\theta$ = 18.70{\textdegree}, 26.30{\textdegree}, and 39.26{\textdegree} correspond to the (020), (021), and (002) planes, confirming the presence of the $\alpha$--phase in the PVDF film. The presence of a strong peak at 2$\theta$ = 20.16{\textdegree}, corresponding to the overlapping (110) and (200) planes, confirms the formation of the $\beta$--phase in the PVDF film. Additionally, the diffraction peaks observed at 2$\theta$ = 36.58{\textdegree} and 42.30{\textdegree}, corresponding to the (101) and (221) planes, respectively, provide further evidence of the $\beta$--phase formation in the PVDF film \cite{fahad2024effective}. All the other PVDF--BST composites also show the presence of the tetragonal phase of BST and $\alpha$--, $\beta$--phases of PVDF, confirming that both components were successfully incorporated while maintaining their distinct crystalline properties.

The micro--Raman spectrum of the BST ceramic sintered at 1300 {\textcelsius} for 4 hours, recorded at RT in the 100--1000 cm$^{-1}\!$ range, is shown in Figure~\ref{Figure:Raman}. Distinct vibrational modes are observed at 193 cm$^{-1}\!$, 251 cm$^{-1}\!$, 303 cm$^{-1}\!$, 515 cm$^{-1}\!$, and 718 cm$^{-1}\!$. The band at 193 cm$^{-1}\!$ corresponds to the A1(TO) phonon mode, which is associated with internal stress or lattice defects that decouple atomic vibrations. A1(TO) mode is also attributed to the peak at 251 cm$^{-1}\!$, which results from vibrations of the Ti--O bond. The peak at 303 cm$^{-1}\!$ is attributed to the $B1$ and $[E(TO) + E(LO)]$ modes, which reflect structural distortions caused by the displacement of Ti atoms within the TiO$_{6}$ octahedra and confirm the tetragonal symmetry of the BST ceramic. The sharp high--frequency peak at 718 cm$^{-1}\!$ indicates the strongest Ba--O bond interaction, while the bands at 515 cm$^{-1}\!$ and 718 cm$^{-1}\!$ are associated with Ba--O bond vibrations. The overall expression for the Raman-active modes is $3[A1(TO) + A1(LO)] + B1+ 4[E(TO) + E(LO)]$ \cite{kumari2021effect}. Moreover, the presence of the 303 cm$^{-1}\!$ peak confirms the tetragonal phase of the BST sample. Hence, this clearly confirms the tetragonal phase of the BST ceramics, which correlates with the micro-Raman analysis with Rietveld refinement data.

The FESEM image of the BST sample sintered for 4 hours at 1300 {\textcelsius} is shown in Figure~\ref{Figure:FESEM} (a). It indicates a smooth, homogeneous, and densely packed microstructure of the BST ceramic, having well--defined grains and grain boundaries. The average grain size of the BST ceramics is approximately 26.47 $\mu$m, as shown in Fig. 5 (b). The large grain size and distinct grain boundaries indicate efficient grain growth during sintering, resulting from Sn substitution at the Ti site. Figure~\ref{Figure:FESEM} (c--h) shows the FESEM micrograph of PVDF--BST composite films (0 wt\%, 5 wt\%, 10 wt\%, 15 wt\%, 20 wt\%, and 25 wt\%), respectively. Grain boundaries are less distinct at lower loading weight percentages (below 15 wt\%) of BST in PVDF, but they become more apparent as the loading weight percentage rises (above 15 wt\%). The local charge distribution may change when BST powder is added in excess of a specific concentration (above 15 wt\%), altering the interfacial forces at the PVDF--BST and PVDF--PVDF interfaces \cite{jaidka2024effect}. Hence, the increasing incorporation of BST powder into the PVDF matrix shows composites with well--defined grains and grain boundaries.

Figure~\ref{Figure:FTIR} shows the Fourier transform infrared (FTIR) spectra of PVDF--BST composite films containing varying weight percentages of BST powder (0 wt\%, 5 wt\%, 10 wt\%, 15 wt\%, 20 wt\%, and 25 wt\%), recorded in the range of 600--1600 cm$^{-1}\!$ at RT. Each PVDF--BST composite film exhibits characteristic absorption bands corresponding to the $\alpha$ and $\beta$ phases of PVDF, where the $\beta$ phase is polar, and the $\alpha$ phase is non--polar. Figure~\ref{Figure:PVDFphase} shows both the $\alpha$ and $\beta$ phases of PVDF film. Different absorption bands are observed for PVDF at 768 cm$^{-1}\!$, 839 cm$^{-1}\!$, 876 cm$^{-1}\!$, 1069 cm$^{-1}\!$, 1116 cm$^{-1}\!$, 1166 cm$^{-1}\!$, 1231 cm$^{-1}\!$, 1275 cm$^{-1}\!$, and 1398 cm$^{-1}\!$. The $\alpha$ phase of PVDF is characterized by an absorption band at 768 cm$^{-1}\!$, which corresponds to skeletal and CF$_{2}$ bending. The $\beta$ phase is attributed to the bands at 839 cm$^{-1}\!$ and 876 cm$^{-1}\!$, which are linked to skeletal CF$_{2}$ stretching and C--C stretching. The bending of the C--C--C group is responsible for the band at 1069 cm$^{-1}\!$ for all phases. CH$_{2}$ wagging and rocking motions are represented by the peaks seen at 1166 cm$^{-1}\!$ and 1231 cm$^{-1}\!$, respectively. Furthermore, the $\beta$ phase of PVDF is indicated by the bands at 1275 cm$^{-1}\!$, and 1398 cm$^{-1}\!$ due to CF$_{2}$ out--of--plane deformation and CH$_{2}$ wagging vibrations, respectively \cite{jaidka2024effect,roy2017electroactive,hari2021influence}. The Beer--Lambert law is used to determine the $\beta$--phase content as \cite{lin2019enhanced,gregorio1994effect},
\begin{equation}
F(\beta) = \frac{X_\beta}{X_\alpha+X_\beta} = \frac{A_\beta}{\left(K_\beta/K_\alpha\right)A_\alpha + A_\beta} = \frac{A_\beta}{1.3 A_\alpha + A_\beta}
\label{eq:BLlaw}
\end{equation}
Here, $X_\alpha$ and $X_\beta$ represent the mass fractions of the $\alpha$ and $\beta$ phases, while $A_\alpha$ and $A_\beta$ denote their respective absorbance values. The values of the absorption coefficients are $K_\alpha = 6.1 {\times} 10^{4}$ cm$^{2}$/mol) and $K_\beta = 7.7 {\times} 10^{4}$ cm$^{2}$/mol \cite{gregorio1994effect}. 

The values of $A_\alpha$ and $A_\beta$ are taken from the FTIR absorption spectra to calculate the $\beta$--fraction by using the above equation. The fraction of $\beta$--phase in PVDF--BST composites with varying loading weight percentages of BST powder is shown in Figure~\ref{Figure:betaphase}. The $\beta$--phase content in the PVDF--BST composite films rises to {\textasciitilde} 90 \% with the rise in BST powder content. Hence, it indicates that the BST powder serves as nucleation sites to promote $\beta$--phase formation. This improvement results from electrostatic interactions between the PVDF polymer chains and the BST ceramics, which help align the PVDF chains into the $\beta$--phase structure.

Figure~\ref{Figure:Dielectric} (a) shows the frequency--dependent dielectric constant ($\varepsilon'$) of PVDF--BST composite films with different weight percentages of BST powder (0 wt\%, 5 wt\%, 10 wt\%, 15 wt\%, 20 wt\%, and 25 wt\%), measured in the frequency range of 100 Hz to 1 MHz at RT. The PVDF--BST composite films exhibit a high dielectric constant ($\varepsilon'$) at low frequencies, which gradually decreases with increasing frequency and eventually stabilizes to a lower value at higher frequencies for all PVDF--BST composite films (0 wt\%, 5 wt\%, 10 wt\%, 15 wt\%, 20 wt\%, and 25 wt\%). All of the PVDF--BST composite films show an increase in the dielectric constant as the weight percentage of BST powder increases. The magnitude of the dielectric constant at 1 kHz of all the PVDF--BST composites is noted in Table~\ref{tab:Parameters}. The stronger local electric field within the PVDF--BST composite films is responsible for the increase in the dielectric constant with increased wt\% of BST powder \cite{kittel2018introduction}. The ionic, dipolar, and electronic polarizations between PVDF and BST are all active at lower frequencies and contribute to the total polarization in the lower frequency range. These contributions decrease as the ions are unable to keep up with the rapidly changing electric field at higher frequencies. As a result, ionic polarizability decreases, lowering the dielectric constant \cite{kumari2022high}.

Figure~\ref{Figure:Dielectric} (b) shows the frequency-dependent tangent loss ($\tan\,\delta$) of PVDF--BST composite films with different weight percentages of BST powder (0 wt\%, 5 wt\%, 10 wt\%, 15 wt\%, 20 wt\%, and 25 wt\%), measured in the frequency range of 100 Hz to 1 MHz at RT. The $\tan\,\delta$ shows a similar behavior to the dielectric constant for all PVDF--BST composites. The magnitude of the $\tan\,\delta$ at 1 kHz of all the PVDF--BST composites is noted in Table~\ref{tab:Parameters}. The $\tan\,\delta$ shows a low value at lower frequencies, which gradually decreases as the frequency increases. The $\tan\,\delta$ shows a slightly decrease in value with an increase in the BST powder loading percentage in PVDF--BST composites. The $\tan\,\delta$ in dielectric materials primarily originates from factors such as surface or interfacial polarization caused by space charge migration, the dipolar response to the frequency of the applied electric field, and the contribution from dc conductivity \cite{jaidka2024effect}. A lower value of $\tan\,\delta$ at lower frequencies indicates more effective dipolar alignment and stronger polarization within the material. The dipoles in PVDF--BST composites have enough time to align with the field direction at low frequencies due to the gradual change in the applied electric field direction, which enhances polarization and decreases the tangent loss with increasing frequency. Hence, the enhancement in dielectric constant and the decrease in the $\tan\,\delta$ for all PVDF--BST composites make them suitable for piezoelectric applications.

Figure~\ref{Figure:Dielectric} (c) shows the variation of conductivity as a function of frequency of PVDF--BST composite films with different weight percentages of BST powder (0 wt\%, 5 wt\%, 10 wt\%, 15 wt\%, 20 wt\%, and 25 wt\%), measured in the frequency range of 100 Hz to 1 MHz at RT. The conductivity exhibits a low value in the low--frequency region, while it increases noticeably at higher frequencies. The overall conductivity increases with an increase in frequency for all PVDF--BST composites with different loading of BST powder. The lower conductivity value at lower frequencies is due to the charge carriers having sufficient time to accumulate at the interfaces. Additionally, as the frequency increases, the charge carriers can no longer follow the alternating field, resulting in a noticeable decrease in polarization and an increase in conductivity. Conductivity increases with increasing frequency for all compositions, exhibiting typical dispersive behavior. The interfacial polarization at the boundaries of PVDF and BST particles, as well as the hopping of charge carriers between localized states, is responsible for this behavior. Moreover, the overall conductivity of the composites increases with increasing BST content in PVDF, attributed to improved interfacial interactions and enhanced charge--transport pathways provided by the dispersed BST powder. The frequency--dependent conductivity follows Jonscher{\textquoteright}s power law as shown below,
\begin{equation}
\sigma_{ac}(\omega) = \sigma_{dc} + A \omega^{n}
\label{eq:JPL}
\end{equation}
Where, $\sigma_{ac}(\omega)$ represents the total conductivity of the material, $\sigma_{dc}(\omega)$ denotes the dc conductivity of the sample, {\textquotedblleft}$A${\textquotedblright} is the pre--exponential parameter that decides the strength of polarization in the material, {\textquotedblleft}$\omega${\textquotedblright} is the angular frequency, and pure dispersive component of ac conductivity is represented by {\textquotedblleft}$n${\textquotedblright}, which has a power law characteristic in terms of angular frequency and exponent {\textquotedblleft}$n${\textquotedblright} ($0 < n < 1$), which indicates the degree of interaction between mobile ions and the surrounding lattices \cite{dhahri2018electrical}. 

The variation of dc conductivity as a function of BST powder loading concentration is shown in Figure~\ref{Figure:Dielectric} (d). The dc conductivity of the PVDF--BST composite film increases gradually with the increase in BST powder content. A common cause for the increase in conductivity with filler loading is the Maxwell--Wagner--Sillars (MWS) polarization mechanism. The MWS polarization mechanism enhances charge mobility and conductivity by accumulating interfacial charges at the boundaries between the filler and the polymer \cite{xia2017maxwell}. This behavior is attributed to the improved charge transport pathways created when BST powder is added to the PVDF matrix. The distance between adjacent BST ceramics decreases in PVDF matrix with increasing BST filler concentration, promoting interfacial polarization and charge hopping across the polymer--ceramic interfaces.

Figure~\ref{Figure:ZM} (a) and (b) show the frequency dependent real ($Z'$), and imaginary impedance ($Z''$) of PVDF--BST composite films with different weight percentages of BST powder (0 wt\%, 5 wt\%, 10 wt\%, 15 wt\%, 20 wt\%, and 25 wt\%), measured in the frequency range of 100 Hz to 1 MHz at RT, respectively. The impedance spectra of all PVDF--BST composite films reveal that $Z'$ and $Z''$ have large magnitudes at low frequencies that sharply decrease as the frequency increases. The magnitude of $Z'$ and $Z''$ becomes extremely small and almost frequency--independent at higher frequencies. The magnitude of both $Z'$ and $Z''$ decreases with the addition of BST filler in the PVDF--BST composites. Grain--boundary contribution and interfacial regions between PVDF and BST filler, leading to the high impedance at low frequencies. The grain boundaries, with high capacitance and resistance, respond too slowly to the alternating electric field as the frequency increases. The magnitude of both $Z'$ and $Z''$ becomes extremely small and nearly frequency-independent at higher frequencies due to potential barriers and localized defects that slow down charge transport between PVDF and BST phases. The decrease in the magnitudes of both real and imaginary impedances with increasing BST loading suggests improved electrical conductivity and charge transport of the PVDF--BST composites. The enhancement is due to the stronger interfacial interactions and the formation of conductive pathways between the BST particles and the PVDF matrix, facilitating easier movement of charge carriers. Hence, the addition of BST filler decreases the resistive nature of PVDF--BST composite films, while encouraging interfacial and space charge polarization effects.

Figure~\ref{Figure:ZM} (c) shows the frequency-dependent real ($M'$) modulus of PVDF--BST composite films with different weight percentages of BST powder (0 wt\%, 5 wt\%, 10 wt\%, 15 wt\%, 20 wt\%, and 25 wt\%), measured in the frequency range of 100 Hz to 1 MHz at RT. The magnitude of the real modulus is minimal at low frequencies and rises with the increase in frequency, while a constant value for $M'$ is observed at higher frequencies. The value of $M'$ decreases with increasing BST loading in the PVDF matrix. The $M'$ exhibits low values at low frequencies due to electrode polarization and charge accumulation at interfaces. Charge carriers are unable to follow the alternating field as the frequency increases, resulting in a decrease in interfacial polarization and an increase in $M'$. The real modulus attains a constant value at high frequencies, indicating the dominance of the BST ceramic filler. A decrease in $M'$ with increasing BST powder content is attributed to the stronger interfacial interactions between PVDF and BST powder, and the limited mobility of polymer chains.

Figure~\ref{Figure:ZM} (d) shows the frequency--dependent imaginary ($M''$) modulus of PVDF--BST composite films with different weight percentages of BST powder (0 wt\%, 5 wt\%, 10 wt\%, 15 wt\%, 20 wt\%, and 25 wt\%), measured in the frequency range of 100 Hz to 1 MHz at RT.  Pure PVDF film exhibits a distinct relaxation peak in the mid--frequency region, indicating the presence of dielectric relaxation attributed to dipolar or interfacial polarization. The magnitude of the relaxation peak of $M''$ decreases with the increase in BST filler content, and shifts towards the lower frequency side. The relaxation peak broadens and becomes less noticeable with increasing BST filler concentrations. The $M''$ peak shifts toward lower frequencies with the increase in filler concentration, indicating that an increase in relaxation time corresponds to a slower polarization process. This behavior is attributed to the limited mobility of PVDF polymer chains near the BST--PVDF interfaces, where dipole reorientation is hindered by strong interfacial interactions when an electric field is applied. Additionally, the magnitude of $M''$ decreases with increasing filler concentration, also due to interfacial coupling between the PVDF matrix and BST filler. Hence, the shift of relaxation peaks towards lower frequencies and decrease of the $M''$ peak confirm slower relaxation dynamics with increasing filler loading and stronger interfacial polarization effects.

Figure~\ref{Figure:Piezo} (a) shows the variation of the d$_{33}$--coefficient as a function of BST powder loading concentration of PVDF--BST composite films with different weight percentages of BST powder (0 wt\%, 5 wt\%, 10 wt\%, 15 wt\%, 20 wt\%, and 25 wt\%), measured at RT. The piezoelectric charge coefficient (d$_{33}$) under applied stress of the PVDF--BST composites increases gradually with increasing BST filler concentration in the PVDF matrix. Pure PVDF exhibits a relatively low d$_{33}$--coefficient {\textasciitilde} 3 pC/N, while the incorporation of BST leads to a steady enhancement of the d$_{33}$ coefficient to {\textasciitilde} 13 pC/N for 25 wt\% of BST filler in PVDF matrix. The improved polarization and interfacial coupling between the BST ceramic particles and the PVDF matrix are responsible for the rise in the d$_{33}$ coefficient with increasing BST filler concentration. Higher piezoelectricity in BST ceramics causes higher polarization efficiency at the PVDF matrix and BST ceramics interface, which attracts more dipoles \cite{li2019high}. Additionally, the addition of BST filler promotes PVDF to form the electroactive $\beta$--phase, thereby greatly enhancing the piezoelectric response. A higher d$_{33}$ value is obtained from the improved mechanical stress transfer and polarization alignment at higher filler loadings due to the development of continuous filler networks and stronger interfacial interactions. Hence, the ability of PVDF--BST composites to exhibit a significant d$_{33}$ coefficient under mechanical stress confirms their strong piezoelectric activity.

Figure~\ref{Figure:Piezo} (b) shows the polarization--electric field (P--E) hysteresis loop of PVDF--BST composite films with different weight percentages of BST powder (0 wt\%, 5 wt\%, 10 wt\%, 15 wt\%, 20 wt\%, and 25 wt\%), measured at RT with a constant electric field amplitude of {\textasciitilde} 180 kV/cm. All the composites exhibit ferroelectric behavior and a suitable symmetrical narrow hysteresis loop. The narrow ferroelectric loop indicates a good remnant polarization under the applied electric field and minimal energy loss during polarization--depolarization cycles. Table~\ref{tab:Parameters} summarizes the calculated remnant polarization ($P_{r}$), coercive field ($E_{c}$), and maximum polarization ($P_{max}$) values at a constant electric field. An increase in $P_{r}$, $P_{max}$, and $E_{c}$ is observed with the addition of the BST filler concentration as compared to the PVDF film. The enhancement of $E_{c}$ implies that higher filler contents require stronger electric fields to switch the polarization. The variation of $P_{r}$ as a function of BST filler concentration is shown in Figure~\ref{Figure:Piezo} (c). Remnant polarization increases with an increase in filler concentration, and shows a maximum $P_{r}$ of 0.0351 $\mu$C/cm$^{2}$ at 25 wt\% BST filler content in PVDF matrix. There are several reasons for an increase in $P_{r}$ with a higher filler content. The enhancement is attributed to combined interfacial and dipolar polarization effects, which promote stronger field--induced polarization as filler concentration increases. Materials with higher remnant polarization are expected to have enhanced piezoelectric properties and can generate higher voltage outputs in nanogenerator applications \cite{singh2018enhanced}. Hence, the increase in remnant polarization from 0.0266 $\mu$C/cm$^{2}$ to 0.0351 $\mu$C/cm$^{2}$ confirms the incorporation of BST in the PVDF matrix.

Ferroelectric hysteresis loop analysis also provides insights into energy storage density and efficiency, which are crucial parameters for energy storage applications. The following formulae are used to determine the recoverable energy density ($W_{rec}$), total energy density ($W_{total}$), energy storage density ($W_{store}$), loss energy density ($W_{loss}$), and energy storage efficiency ($\eta$) in the area enclosed by the P--E hysteresis loop \cite{hota2023analysis}.
\begin{equation}
W_{rec} = \int_{P_{r}}^{P_{max}}E\,dp
\end{equation}

\begin{equation}
W_{total} = \int_{0}^{P_{max}}E\,dp
\end{equation}

\begin{equation}
W_{store} = W_{rec} + W_{loss}
\end{equation}

\begin{equation}
\eta (\%) = \frac{W_{store}- W_{loss}}{W_{store}} \times 100
\end{equation}
The calculated $W_{rec}$, $W_{loss}$, $W_{store}$, and $\eta$ from the P--E hysteresis loops for PVDF--BST composites are noted in Table~\ref{tab:Parameters}. The BST content affects the energy storage performance of PVDF--BST composites. Figure~\ref{Figure:Piezo} (d) shows the variation of $W_{store}$ and energy storage efficiency as a function of BST filler content in PVDF matrix. The total energy storage density ($W_{store}$) increases gradually from pure PVDF to PVDF--25 wt\% BST composite, indicating improved polarization capability as well as dielectric constant. An ideal balance between polarization enhancement and hysteresis behavior is suggested by the recoverable energy density ($W_{rec}$), which initially decreases at low BST loading and increases at higher concentrations. On the other hand, with the addition of BST, the loss energy density ($W_{loss}$) exhibits an overall increasing trend, which is explained by increased hysteresis and interfacial polarization losses. Consequently, the energy storage efficiency ($\eta$) declines at low BST content and partially recovers at higher loadings before stabilizing at {\textasciitilde} 40--43\% \cite{niu2015effect,das2024multi}.

Figure~\ref{Figure:Mechanism} illustrates the working mechanism of the piezoelectric sensor under both mechanical loading and unloading conditions. Randomly oriented dipoles generate very little net polarization and electrical output in their initial condition. The dipoles align along the stress direction under compressive loading, inducing polarization and charge accumulation at the electrodes, which enhances the electrical signal. When the load is released, partial dipole relaxation causes the polarization to decrease or reverse, resulting in an output with the opposite polarity. Dipoles return to a random orientation in the neutral state, restoring the decrease in net polarization and reducing the electrical outputs \cite{fahad2024effective,sahu2021piezoelectric}.

Figure~\ref{Figure:OCdata} (a--d) shows the piezoelectric energy harvesting performance of PVDF--BST composite films with different weight percentages of BST powder (0 wt\%, 5 wt\%, 10 wt\%, 15 wt\%, 20 wt\%, and 25 wt\%), measured at RT. Figure~\ref{Figure:OCdata} (a) and (b) show the time--dependent open--circuit output voltage and the corresponding peak--to--peak voltage, respectively. Figure~\ref{Figure:OCdata} (c) and (d) present the time--dependent closed--circuit output current and the corresponding peak--to--peak current, respectively. The piezoelectric outputs of all devices are systematically analyzed by a motor based tapping device at a fixed frequency of 5 Hz and an applied force of 5 N, demonstrating effective electromechanical response without the requirement of external electrical poling. The time--dependent open--circuited voltage and closed-circuited current signals clearly show an increase in the amplitude of voltage and current with increasing BST amount. Accordingly, the peak--to--peak voltage ($V_{p-p}$) and the peak--to--peak current ($I_{p-p}$) increase monotonically from pure PVDF to the 25 wt\% BST filler composites, demonstrating a consistent enhancement in voltage and current output with BST filler incorporation.

The observed enhancement of output voltage originates from the high dielectric permittivity and relaxor ferroelectric nature of BST, which promotes interfacial polarization and facilitates stress--induced dipole alignment within the PVDF matrix. The addition of BST also eliminates the need for external electrical poling by promoting the formation and stabilization of the electroactive $\beta$--phase of PVDF through a self--poling effect \cite{das2024multi,bhattacharjee2020dielectric,karan2019designing}. The deformation of the composite film under mechanical excitation induces larger polarization changes in composites with higher BST content, resulting in higher charge density and enhanced voltage generation, as reflected in the increasing $V_{p-p}$ \cite{elorika2025multifunctional}.  Similarly, enhanced polarization dynamics and more efficient charge transport across the polymer--ceramic interfaces are the causes of the increase in output current with an increase in BST content. The improved dielectric response makes the composite more capacitive, allowing charges to move faster when the load changes, which raises $I_{p-p}$ \cite{elorika2025multifunctional_bzt}. Hence, the enhanced output voltage and current confirm that the addition of BST fillers significantly improves output performance by improving interfacial polarization, dielectric permittivity, and electroactive phase content synergistically.

Figure~\ref{Figure:Loaddata} (a), (b), and (c) show the variation of output voltage, current, and corresponding calculated output power of PVDF--25 wt\% BST composite films as a function of load resistance (1 k$\Omega$,10 k$\Omega$,75 k$\Omega$, 1 M$\Omega$, 5 M$\Omega$, 10 M$\Omega$, and 20 M$\Omega$) connected in parallel, measured at RT. The output voltage increases as the load resistance increases, reaching a near--saturation behavior at a resistance of 10 k$\Omega$. A gradual decline is noticed with further increases in the resistance values. On the other hand, the output current steadily declines, whereas the output voltage remains constant as the load resistance increases. This complementary change in voltage and current with load resistance demonstrates inherent electrical performance under external loading conditions. The initial increase in output voltage is related to the decreased current flow through the load, which minimizes voltage drop across the internal impedance of PVDF--BST composites, allowing a larger portion of the generated voltage to appear across the external resistance \cite{radeef2025advances}. The output voltage decreases gradually beyond 10 k$\Omega$, indicating an impedance mismatch between the composite film and the external circuit \cite{das2024multi}. When the load resistance exceeds the internal impedance, energy transfer efficiency decreases due to limited current flow and inherent dielectric losses in the piezoelectric material, resulting in a reduction in the measured output voltage \cite{lin2025ultrahigh}. The current output is higher at lower load resistances because charge flows more easily across the external circuit. A comparative study of the output performance of the fabricated PVDF--25 wt\% BST composite with different piezoelectric generators reported in the literature is presented in Table~\ref{tab:Comparison}. The calculated power increases with load resistance, reaches a peak at an intermediate resistance, and then declines at higher resistances. According to the maximum power transfer theorem, the peak power point corresponds to an internal resistance of {\textasciitilde} 10 k$\Omega$ in the PVDF--25 wt\% BST, indicating the best impedance matching between the nanogenerator and the external load \cite{das2024multi}. The recorded maximum power demonstrates the improved effective electromechanical energy conversion capabilities.

Figure~\ref{Figure:Loaddata} (d) depicts the time--dependent open--circuited output voltage signal of the device with 25 wt\% BST filler during repetitive finger tapping. Insect of Figure~\ref{Figure:Loaddata} (d) shows the pictorial presentation of the practical operation of the device under finger tapping. The output voltage exhibits stable, repeatable oscillations over time, indicating an effective piezoelectric response and continuous charge generation under dynamic mechanical loading. The absence of considerable signal loss or drift suggests the composite film is mechanically strong and electrically stable. It also demonstrates the ability to harvest biomechanical energy from human motion. The measurable electrical output from manual excitation confirms the suitability of the energy--harvesting device for wearable and self--powered sensing applications.

\section{Conclusion}

In this study, flexible PVDF--BST composite films were successfully synthesized via a solution casting technique using single phase tetragonal BST ceramic fillers with \textit{P4mm} symmetry, followed by the fabrication of a PEH device for mechanical energy harvesting. Rietveld analysis confirms the phase purity of the BST ceramic, with lattice parameters a = b = 4.0056 {\AA} and c = 4.0170 {\AA}. XRD analysis confirms the coexistence of PVDF polymer and BST ceramic phases in the composite films, while Raman spectroscopy identified the characteristic lattice vibrations of the BST ceramic filler. FESEM measurements indicate well--defined grains with increasing filler loadings, implying homogeneous dispersion within the polymer matrix. Increasing BST leads to a considerable increase in electroactive $\beta$--phase content from 75\% to 90\% in the composites, resulting in enhanced polarization. Dielectric studies indicate an increased dielectric constant with controlled dielectric loss, especially for the PVDF--25 wt\% BST composite. The d$_{33}$ coefficient gradually rises with increasing BST concentration, reaching {\textasciitilde} 13 pC/N for the PVDF--25 wt\% BST composite. P--E loop measurements revealed improved remnant polarization (0.0351 $\mu$C/cm$^{2}$) and a high energy storage density (12.754 mJ/cm$^{3}$). The PVDF--25 wt\% BST composite achieves a maximum power output of 11.44 {\textpm} 1.13 $\mu$W with an output voltage of 28.18 {\textpm} 1.47 V and a current of 0.406 {\textpm} 0.034 $\mu$A at an ideal resistance of 10 k$\Omega$. Further, finger--tapping tests generated an open--circuit voltage of {\textasciitilde} 1.5 V, demonstrating effective biomechanical energy conversion. Overall, the combined energy storage capability, electrical energy--harvesting output, and biomechanical energy--harvesting performance confirm the integrated multifunctionality and practical potential of the PVDF--25 wt\% BST composite device for flexible, self--powered electronic applications.

\section*{CRediT authorship contribution statement}

\textbf{Subhasis Sarangi:} Conceptualization, Synthesis, Data curation, Formal analysis, Writing--original draft.\\
\textbf{Saurabh Kumar Mishra, Archana Hota:} Synthesis, Data curation, Investigation. \\ 
\textbf{Amritendu Roy:}  Resources, Formal analysis, Investigation, Writing--review \& editing.  \\
\textbf{P. M. Sarun:} Resources, Investigation, Supervision and Writing--Review editing.

\section*{Declaration of competing interest}
The authors declare that they have no known competing financial interests or personal relationships that could have influenced the work reported in this paper.

\section*{Acknowledgement}

Subhasis Sarangi (22DR0228), Saurabh Kumar Mishra (22DR0327) acknowledge the Indian Institute of Technology (Indian School of Mines), Dhanbad, for providing research Fellowship. 

\section*{Data availability}

Data will be made available on request.

\newpage

\newpage
{\normalsize \listoftables}

{\normalsize \listoffigures}

\newpage
\section*{\normalsize Tables}

\begin{table}[ht]
\centering
\centering\doublespacing
\begin{tabular}{m{3.0cm}cccccc}
\hline
\multicolumn{7}{c}{\textbf{PVDF--$x$ wt\% BST}} \\
\hline
\textbf{$x$} & \textbf{0} & \textbf{5} & \textbf{10} & \textbf{15} & \textbf{20} & \textbf{25} \\
\hline
$\varepsilon'$ (1 kHz) & 9.0241 & 9.9458 & 10.606 & 12.400 & 15.566 & 17.337\\
$\tan\,\delta$ (1 kHz) & 0.3457 & 0.2691 & 0.2517 & 0.2948 & 0.2608 & 0.2633\\
$P_{r}$ ($\mu$C/cm$^{2}$) & 0.0266 & 0.0317 & 0.0322 & 0.0321 & 0.0347 & 0.0351\\
$P_{max.}$ ($\mu$C/cm$^{2}$) & 0.0824 & 0.0854 & 0.0910 & 0.1013 & 0.1002 & 0.1020\\
$E_{c}$ (kV/cm) & 56.282 & 59.974 & 58.934 & 52.823 & 58.993 & 57.380\\
$W_{rec}$ (mJ/cm$^{3}$) & 4.5541 & 3.9994 & 4.4078 & 5.2630 & 5.0628 & 5.1934\\
$W_{loss}$ (mJ/cm$^{3}$) & 5.7978 & 6.9206 & 7.0427 & 6.9505 & 7.5528 & 7.5609\\
$W_{store}$ (mJ/cm$^{3}$) & 10.346 & 10.920 & 11.450 & 12.213 & 12.621 & 12.754\\
$\eta$ (\%) &  44 & 37 & 38 & 43 & 40 & 41\\
\hline
\end{tabular}
\caption{Measured dielectric constant, tangent loss, d$_{33}$ coefficient, and different parameters of PVDF--BST composite films with different weight percentages of BST powder (0 wt\%, 5 wt\%, 10 wt\%, 15 wt\%, 20 wt\%, and 25 wt\%), measured in the frequency range of 100 Hz to 1 MHz at RT. }
\label{tab:Parameters}
\end{table}

\newpage
\begin{table}[ht]
\centering
\centering\doublespacing
\resizebox{\textwidth}{!}{
\begin{tabular}{llccccc}
\hline
Polymer & Ceramics & Poled & Voltage (V) & Current (A) & Load resistance ($\Omega$) & Reference \\
\hline
PVDF--HFP & PANI--CH$_{3}$NH$_{3}$PbI$_{3}$ & No & 5 & --- & 10 M & \cite{barman2023self} \\
PVDF--HFP &  Zn--BCZT & No & 3.3 & --- & 1 M & \cite{ben2023robust} \\
PVDF--HFP &  Dopamine--modified BCZT & Yes & 10 & 0.75 $\mu$ & 5.5 M & \cite{chary2020dopamine} \\
PVDF--TrFE &  Ca--doped ZnO & No & 0.289 & --- & --- & \cite{sahoo2020approach} \\
PVDF--TrFE &  BZT--BCT & Yes & 13.01 & --- & 3.7 M & \cite{liu2020flexible} \\
PVDF &  PZT & No & 55 & --- & 10 M & \cite{wankhade2020pvdf} \\
PVDF &  BTO & Yes & 7.2 & 38 n & --- & \cite{sahu2021piezoelectric} \\
PVDF &  Ba$_{0.97}$Ca$_{0.03}$TiO$_{3}$ & No & 25 & --- & --- & \cite{elorika2025flexible} \\
\textbf{PVDF} &  \textbf{BST (25 wt\%)} & \textbf{No} & \textbf{3.22} & \textbf{16.61 n} & --- & \textbf{This work} \\
\textbf{PVDF} &  \textbf{BST (25 wt\%)} & \textbf{No} & \textbf{28.176} & \textbf{0.406} $\mu$ & \textbf{10 k} & \textbf{This work} \\
\hline
\end{tabular}
}
\caption{Comparative study of the fabricated PVDF--25 wt\% BST composite with the output performance of different piezoelectric generators available in the literature.}
\label{tab:Comparison}
\end{table}

\newpage

\section*{\normalsize Figures}

\begin{figure}[H]
\centering
  \includegraphics[width=1.0\textwidth]{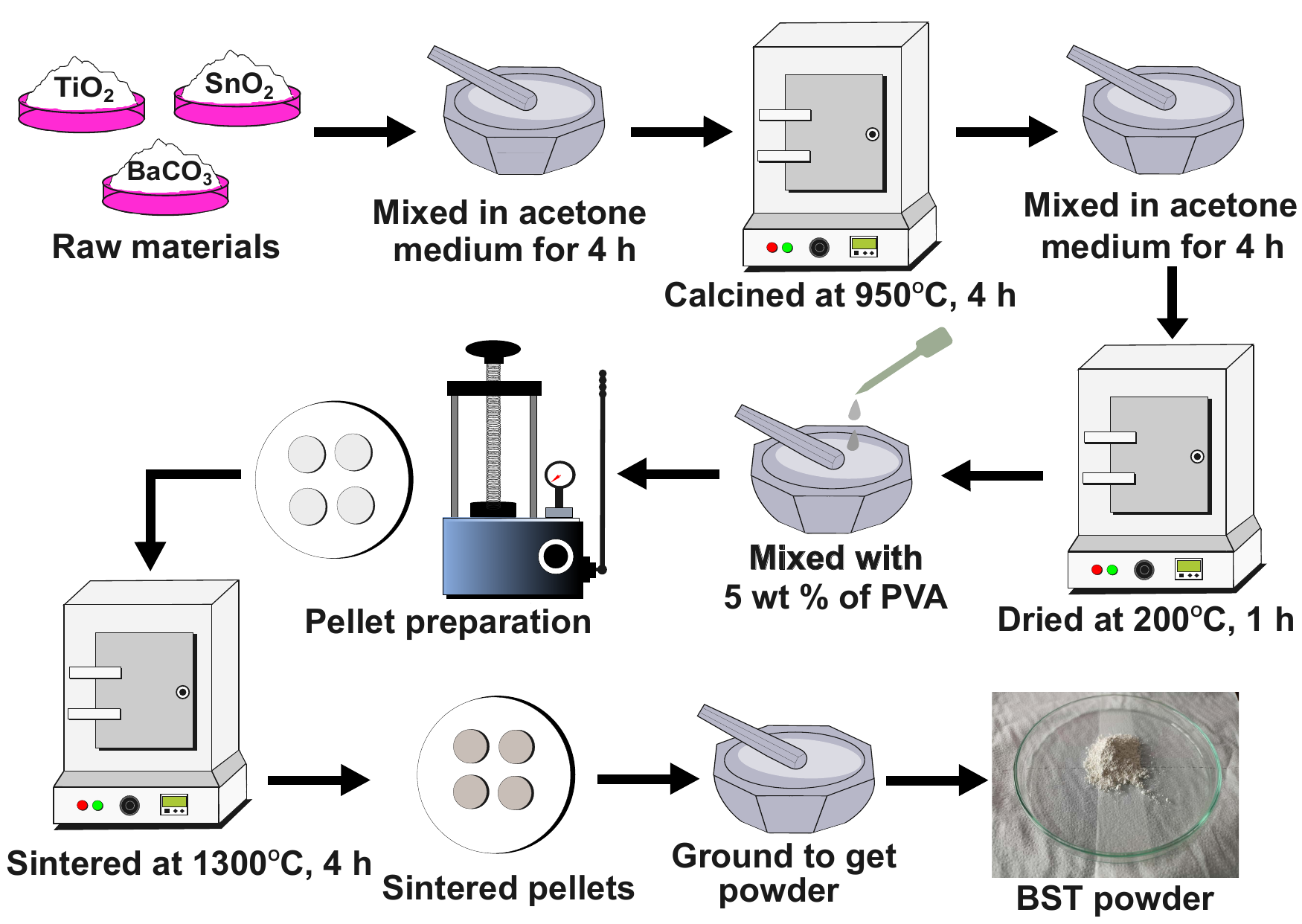}
\caption{Experimental procedure to prepare BaSn$_{0.05}$Ti$_{0.95}$O$_{3}$ ceramic powder sintered at 1300 {\textcelsius} for 4 hours.}
 \label{Figure:SSR}
\end{figure}

\newpage
\begin{figure}[H]
\centering
  \includegraphics[width=1.0\textwidth]{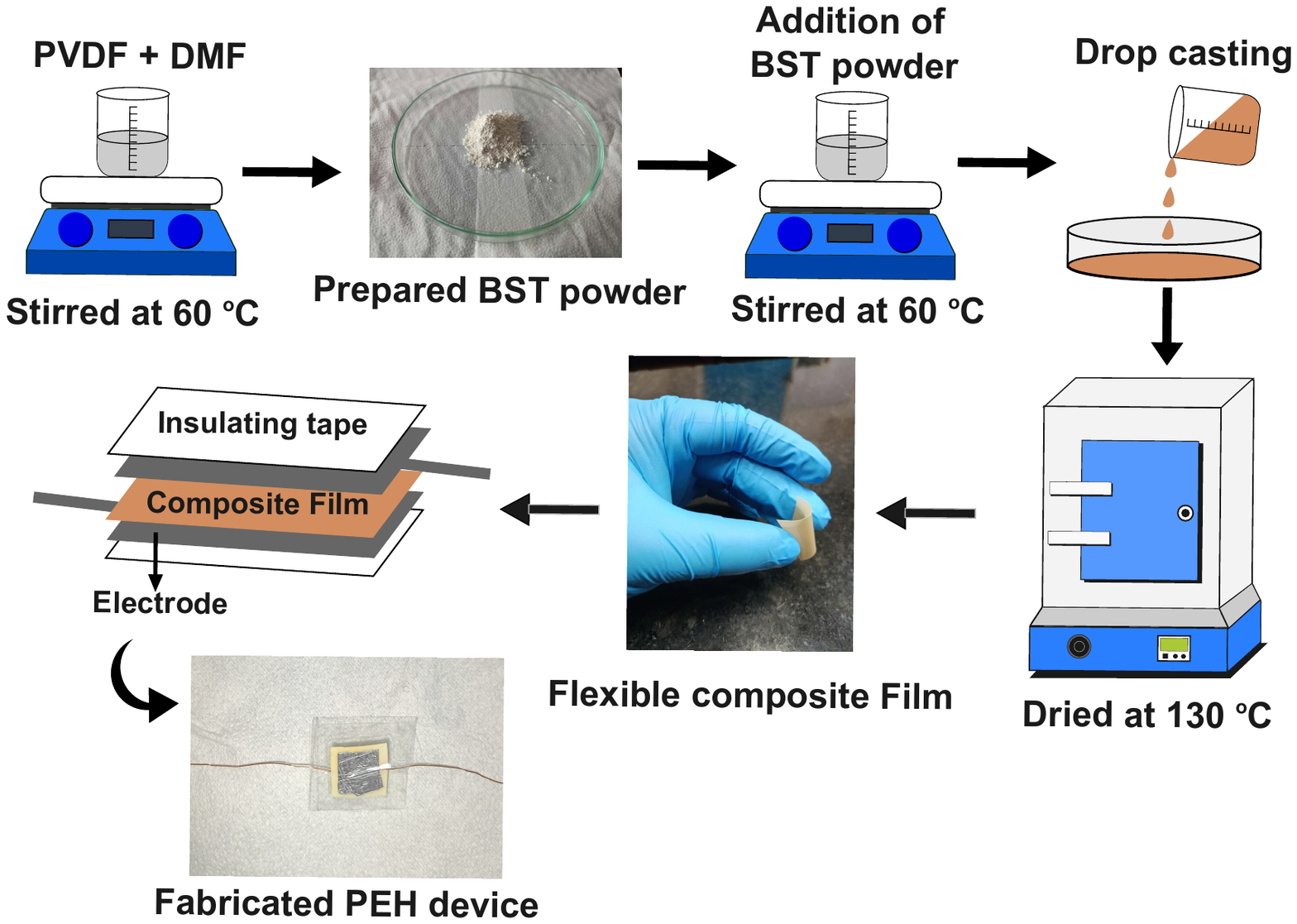}
\caption{Experimental procedure to prepare PVDF--BST composite and fabrication method of PEH device.}
 \label{Figure:SC}
\end{figure}

\newpage
\begin{figure}[H]
\centering
  \includegraphics[width=1.0\textwidth]{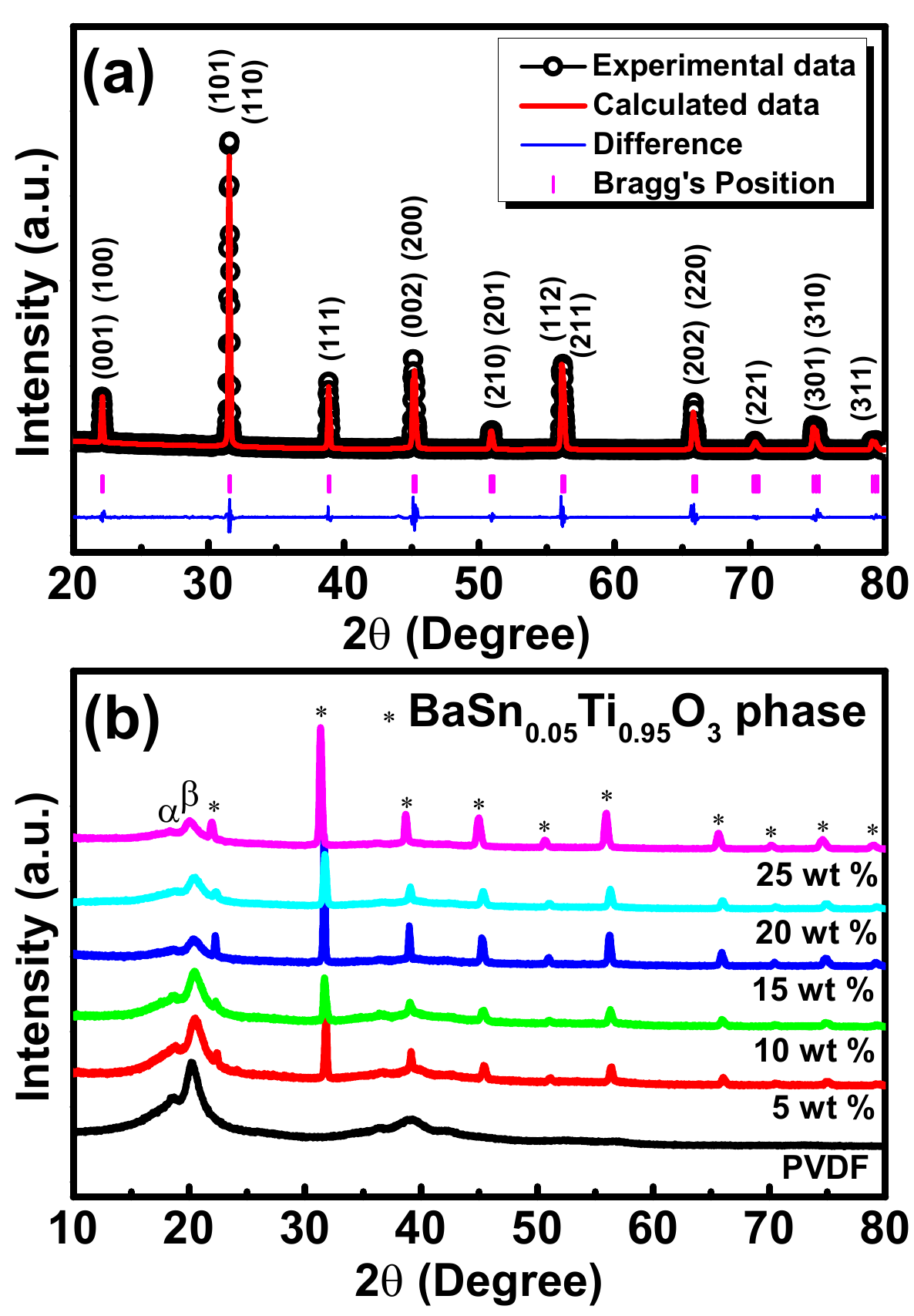}
\caption{(a) Rietveld refinement data of BST sintered at 1300 {\textcelsius} for 4 h, (b) XRD analysis of different PVDF--BST composite films (0 wt\%, 5 wt\%, 10 wt\%, 15 wt\%, 20 wt\%, and 25 wt\%).}
 \label{Figure:XRD}
\end{figure}

\newpage
\begin{figure}[H]
\centering
  \includegraphics[width=0.9\textwidth]{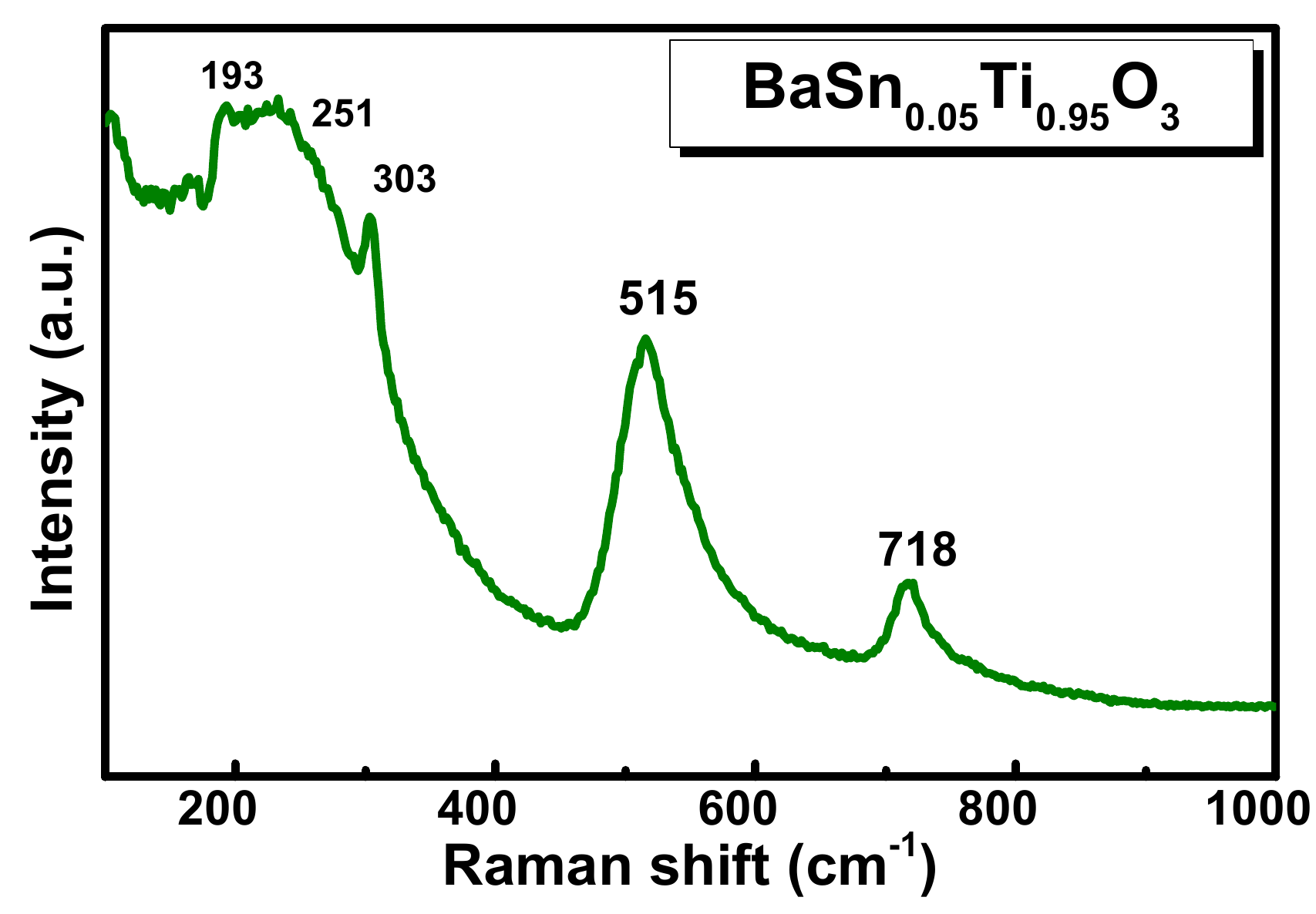}
\caption{Raman spectrum of BaSn$_{0.05}$Ti$_{0.95}$O$_{3}$ ceramic sintered at 1300 {\textcelsius} for 4 h.}
 \label{Figure:Raman}
\end{figure}

\newpage
\begin{figure}[H]
\centering
  \includegraphics[width=0.99\textwidth]{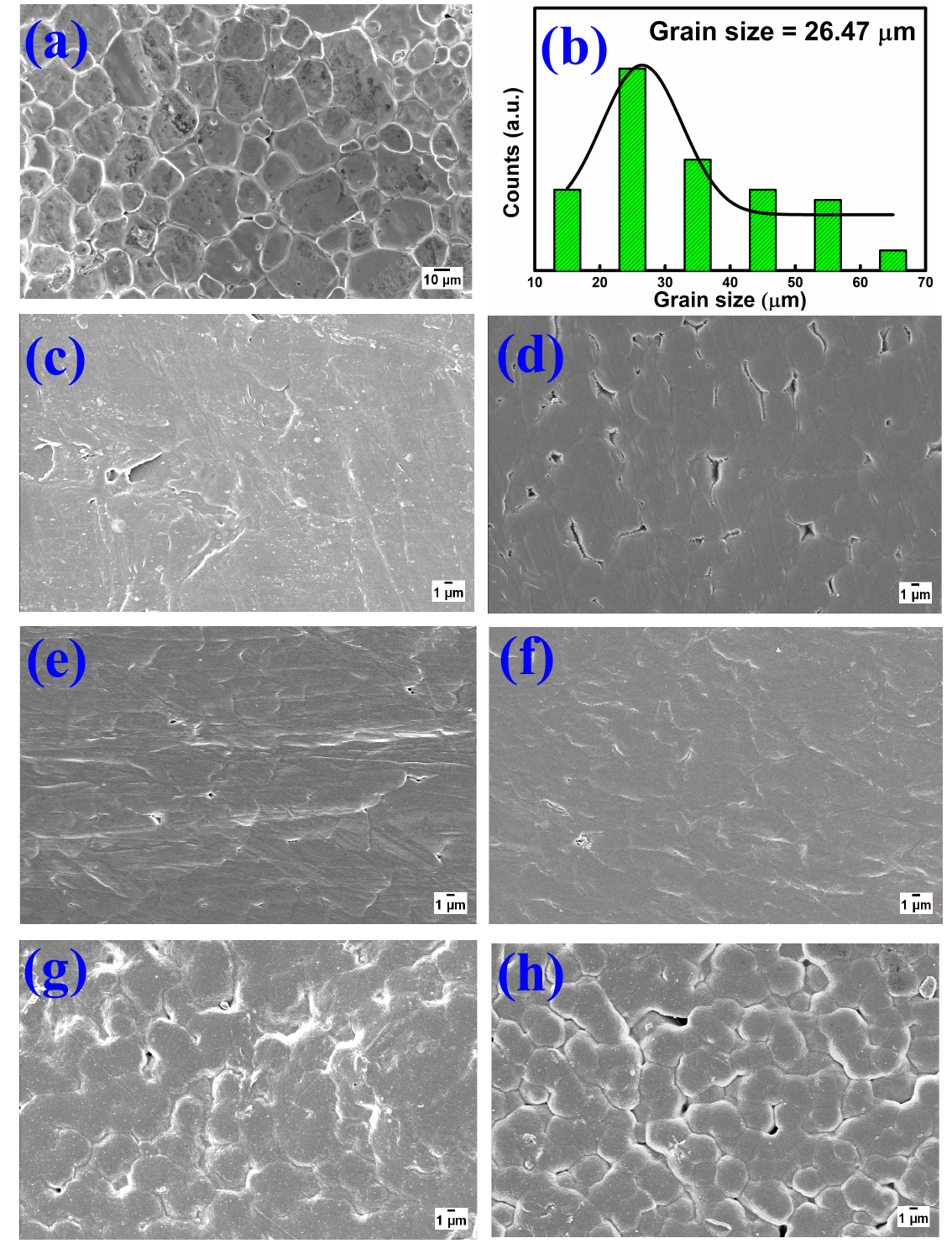}
 \caption{(a) FESEM image, and (b) Average grain size analysis of the BST ceramic sintered at 1300 {\textcelsius} for 4 hours, (c--h) FESEM image analysis of PVDF--BST composites at RT.}
 \label{Figure:FESEM}
\end{figure}

\newpage
 \begin{figure}[H]
\centering 
  \includegraphics[width=1.0\textwidth]{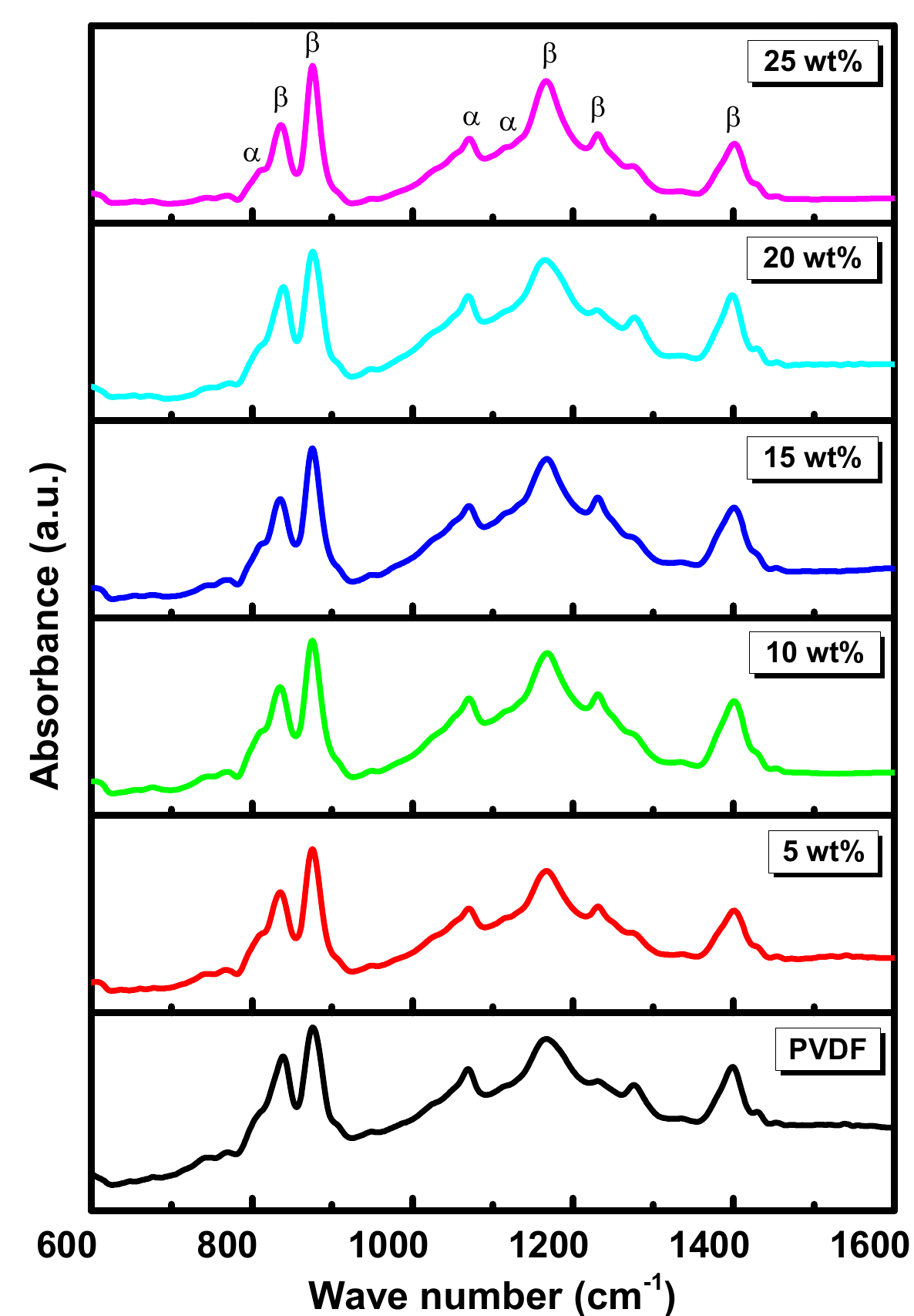}
\caption{FTIR spectra of PVDF--BST composite films containing varying weight percentages of BST powder (0 wt\%, 5 wt\%, 10 wt\%, 15 wt\%, 20 wt\%, and 25 wt\%), measured at RT.} 
 \label{Figure:FTIR}
\end{figure}

\newpage
\begin{figure}[H]
\centering
  \includegraphics[width=1.0\textwidth]{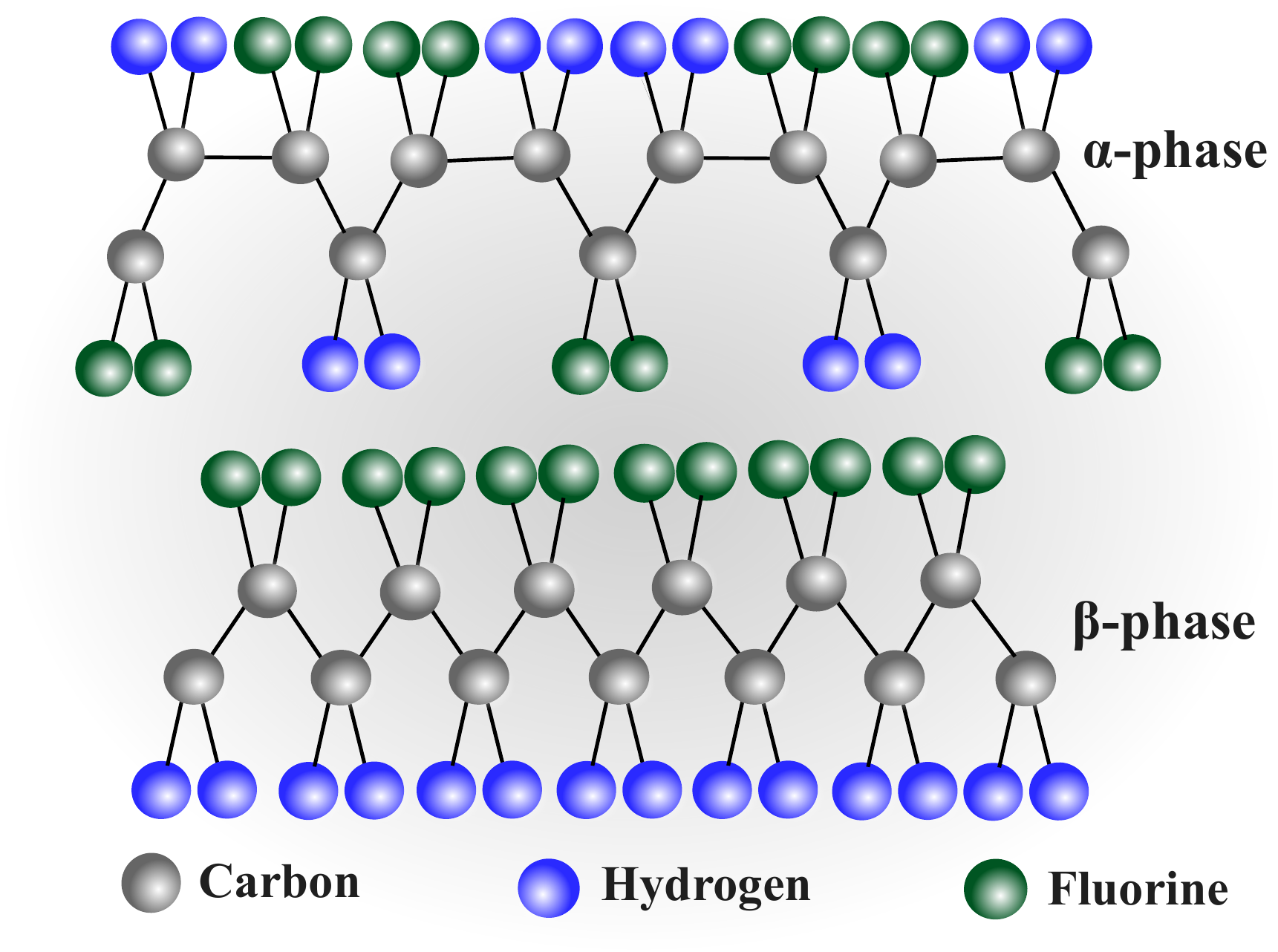}
\caption{Illustration of $\alpha$ and $\beta$ phases of PVDF matrix.}
 \label{Figure:PVDFphase}
\end{figure}

\newpage
\begin{figure}[H]
\centering
  \includegraphics[width=1.0\textwidth]{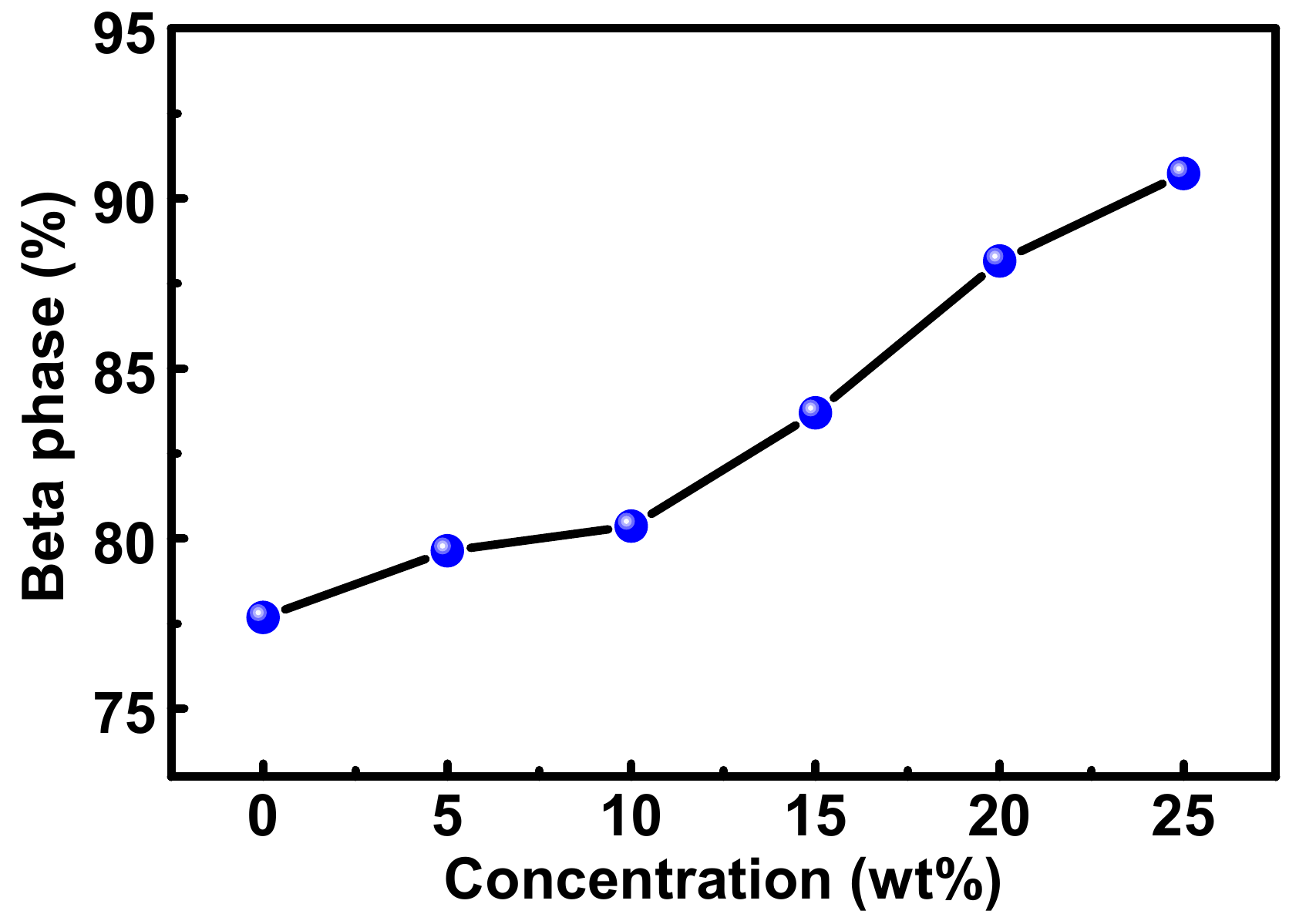}
\caption{The fraction of $\beta$--phase in PVDF--BST composites with varying loading weight percentages of BST powder.}
 \label{Figure:betaphase}
\end{figure}

\newpage
\begin{figure}[H]
\centering
  \includegraphics[width=1.0\textwidth]{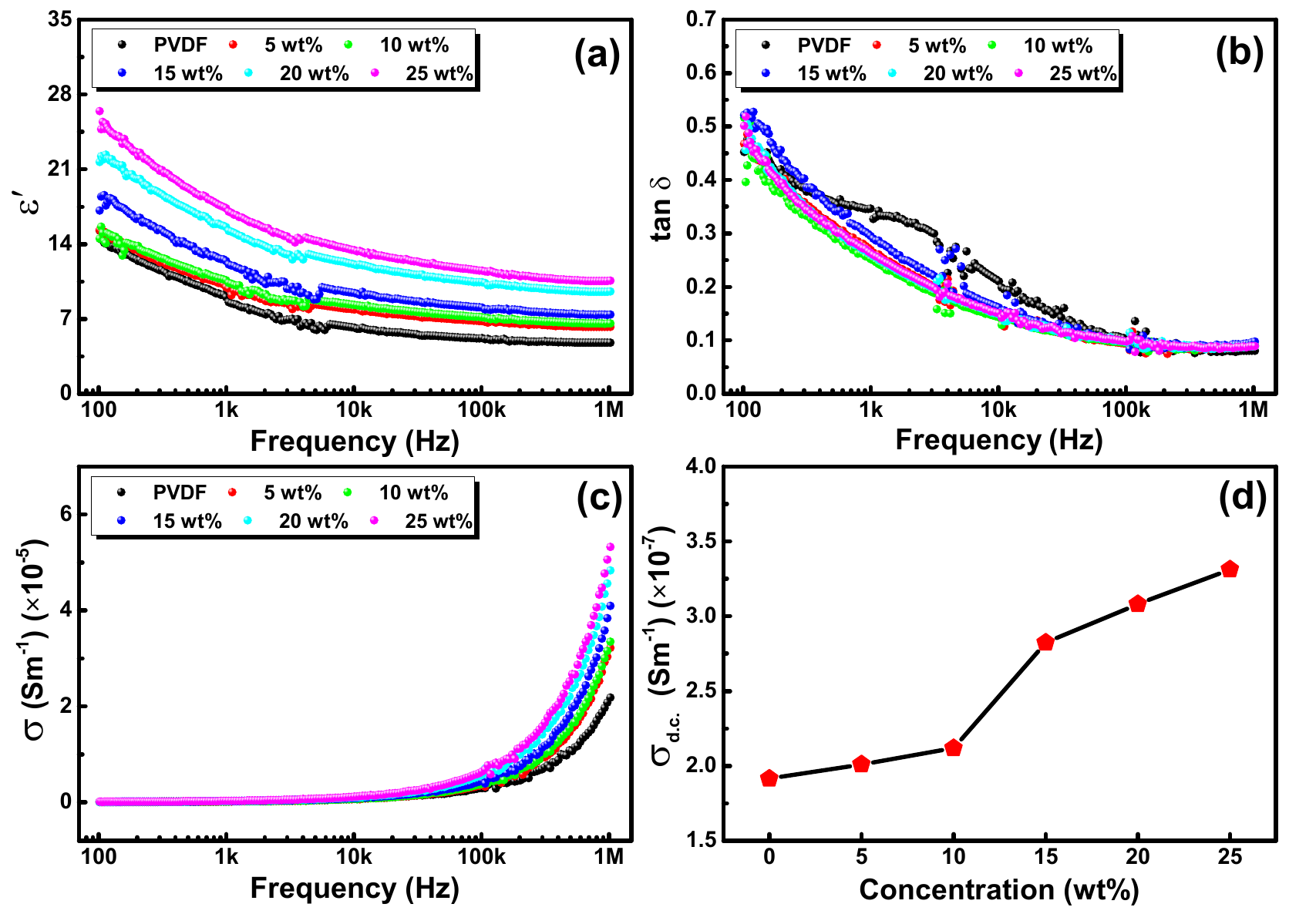}
\caption{(a) Frequency-dependent dielectric constant, (b) Frequency--dependent tangent loss ($\tan\,\delta$), (c) Frequency--dependent electrical conductivity, and (d) dc conductivity vs. loading wt\% of BST powder of PVDF-BST composite films with different weight percentages of BST powder (0 wt\%, 5 wt\%, 10 wt\%, 15 wt\%, 20 wt\%, and 25 wt\%), measured at RT. }
 \label{Figure:Dielectric}
\end{figure}

\newpage
\begin{figure}[H]
\centering
  \includegraphics[width=1.0\textwidth]{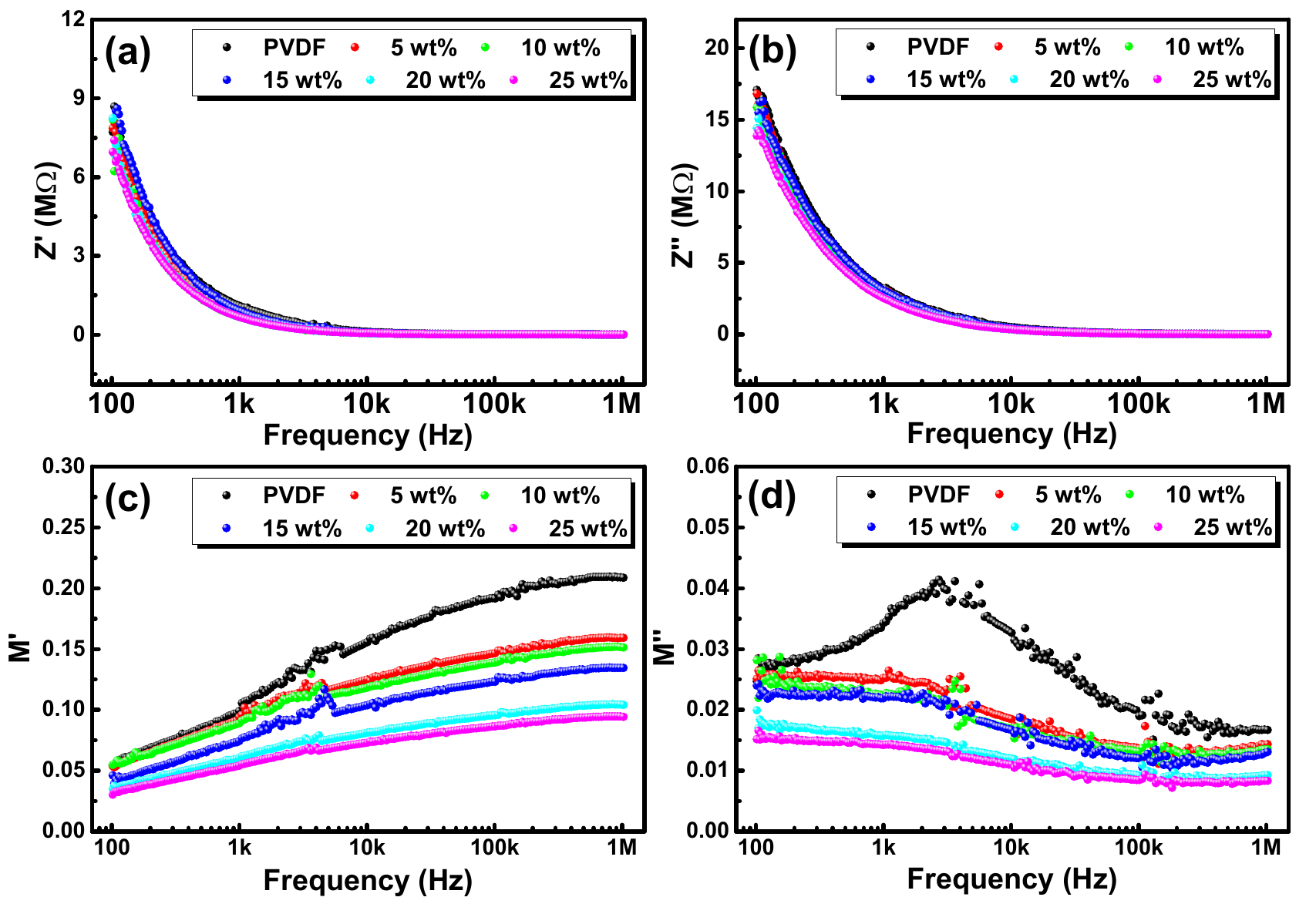}
\caption{Frequency--dependent (a) real impedance ($Z'$), (b) imaginary impedance ($Z''$), (c) real modulus ($M'$), and (d) imaginary modulus ($M''$) of PVDF--BST composite films with different weight percentages of BST powder (0 wt\%, 5 wt\%, 10 wt\%, 15 wt\%, 20 wt\%, and 25 wt\%), measured in the frequency range of 100 Hz to 1 MHz at RT. }
 \label{Figure:ZM}
\end{figure}

\newpage
\begin{figure}[H]
\centering
  \includegraphics[width=0.99\textwidth]{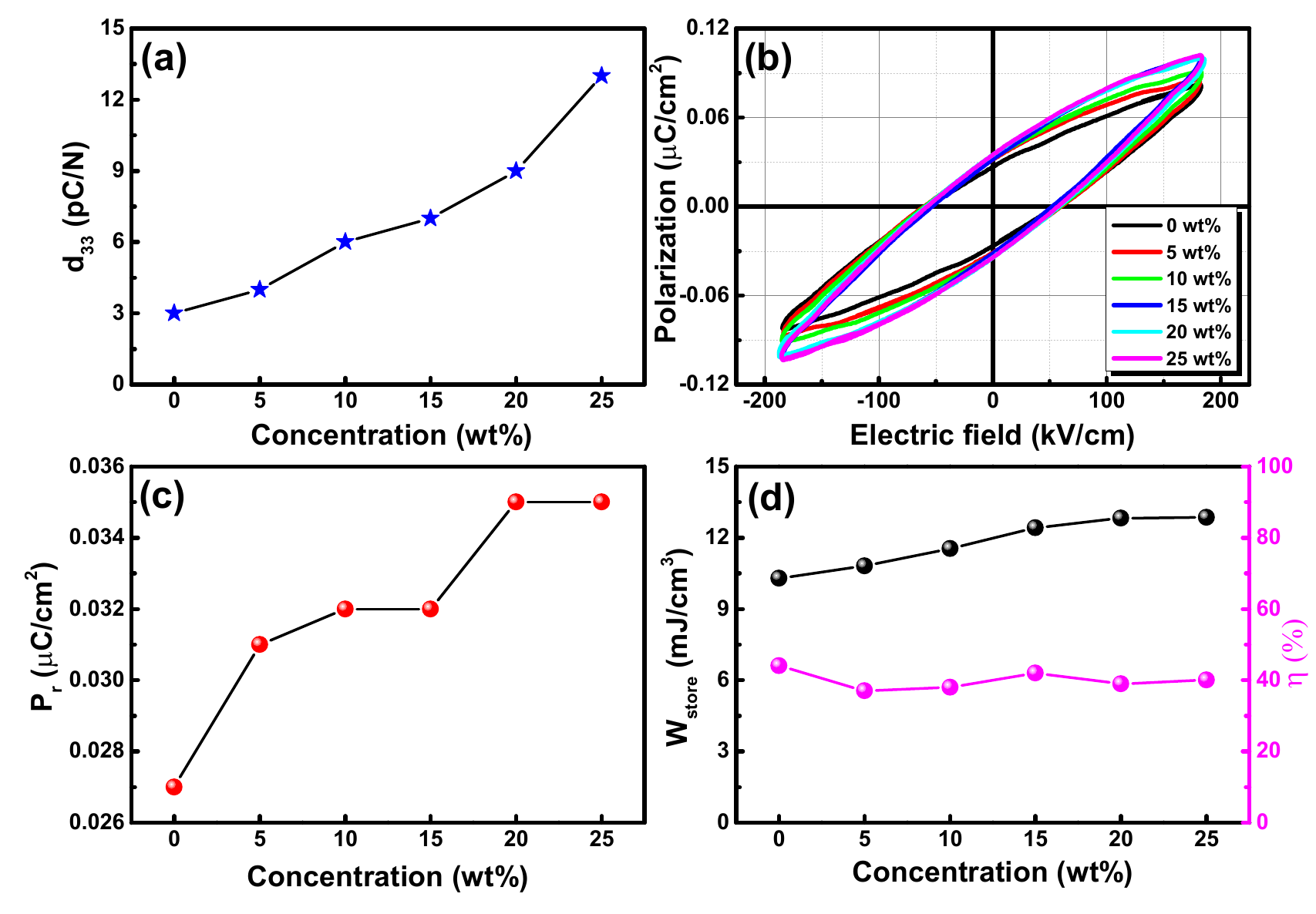}
\caption{(a) the variation of the d$_{33}$--coefficient as a function of BST powder loading concentration, (b) the polarization--electric field (P--E) hysteresis loop, (c) remnant polarization vs. BST powder loading concentration, and (d) variation of energy storage density and efficiency as a function of BST powder loading concentration of PVDF--BST composite films with different weight percentages of BST powder (0 wt\%, 5 wt\%, 10 wt\%, 15 wt\%, 20 wt\%, and 25 wt\%), measured at RT. }
 \label{Figure:Piezo}
\end{figure}

\newpage
\begin{figure}[H]
\centering
  \includegraphics[width=1.0\textwidth]{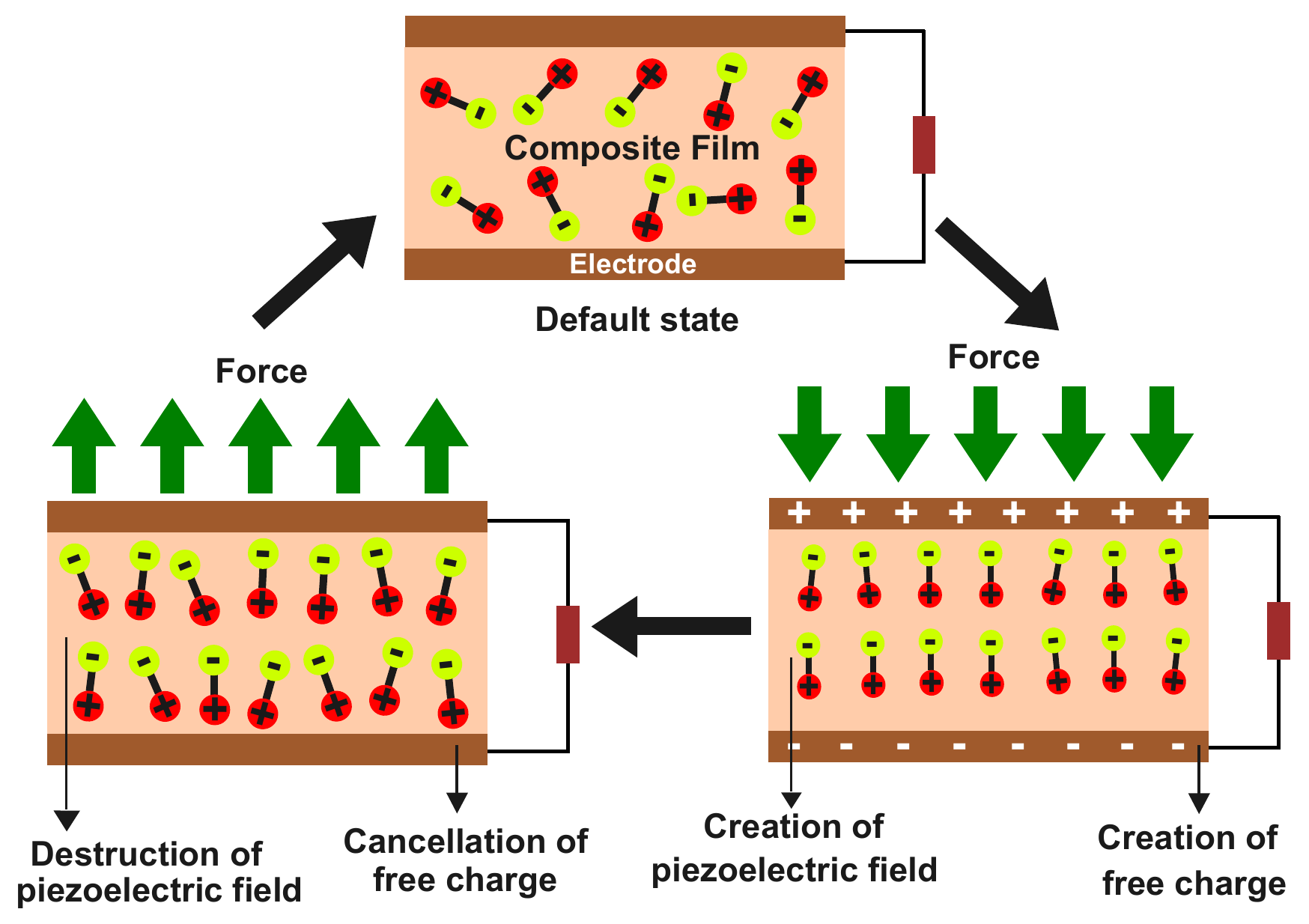}
\caption{The working principle of the piezoelectric sensor in the presence and absence of an external force.}
 \label{Figure:Mechanism}
\end{figure}

\newpage
\begin{figure}[H]
\centering
  \includegraphics[width=0.99\textwidth]{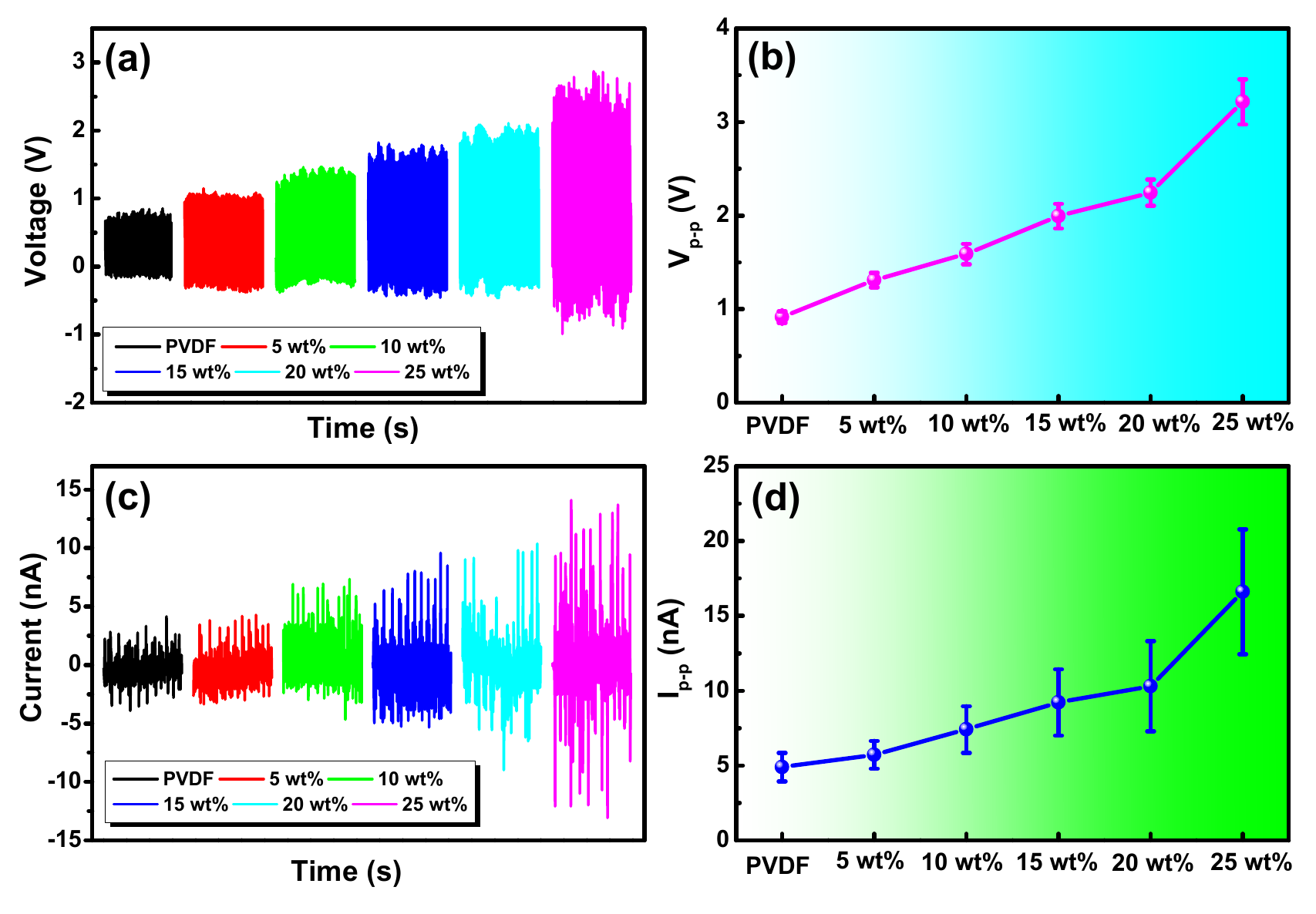}
\caption{(a) Variation of open-circuited output voltage as a function of time, (b) variation of peak--to--peak voltage as a function of different fillers of BST loading (0 wt\%, 5 wt\%, 10 wt\%, 15 wt\%, 20 wt\%, and 25 wt\%), (c) variation of close--circuited output current as a function of time, and (d) variation of peak--to--peak current as a function of different fillers of BST loading (0 wt\%, 5 wt\%, 10 wt\%, 15 wt\%, 20 wt\%, and 25 wt\%).}
 \label{Figure:OCdata}
\end{figure}

\newpage
\begin{figure}[H]
\centering
  \includegraphics[width=0.99\textwidth]{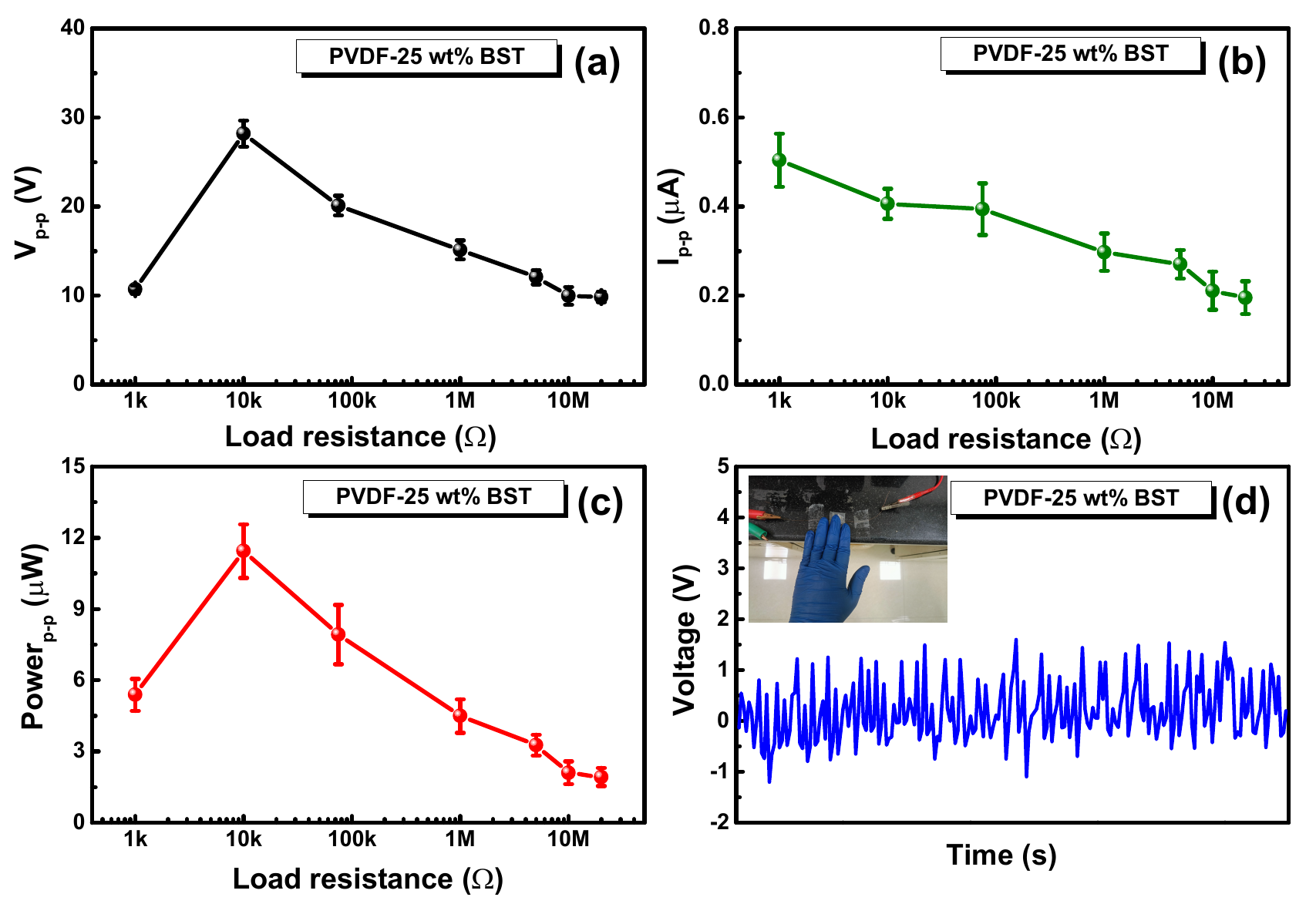}
\caption{Variation of peak to peak (a) voltage, (b) current, (c) power as a function of load resistance, and (d) finger tapped open circuited output voltage with pictorial presentation of the practical operation of the device under finger tapping of PVDF--25 wt\% BST composite films measured at RT. }
 \label{Figure:Loaddata}
\end{figure}

\end{document}